\documentclass[aps,prl,reprint,nobibnotes,superscriptaddress,amsmath,amssymb,longbibliography]{revtex4-2}
\usepackage{graphicx}
\usepackage[hidelinks]{hyperref}
\newcommand{\papertitle}{A Perfect-Fluid Metric Need Not Determine Velocity Isotropy\texorpdfstring{\\}{ }in Static Einstein--Vlasov Spheres}
\hypersetup{pdftitle={\papertitle},pdfauthor={Hanjun Zou},pdfsubject={Static, finite-radius Einstein--Vlasov equilibria}}

\begin{document}
\title{\papertitle}
\author{Hanjun Zou}
\email[Contact author: ]{zouhanjun24@mails.ucas.ac.cn}
\affiliation{School of Fundamental Physics and Mathematical Sciences, Hangzhou Institute for Advanced Study, UCAS, Hangzhou 310024, China}
\affiliation{Taiji Laboratory for Gravitational Wave Universe (Beijing/Hangzhou), University of Chinese Academy of Sciences, Beijing 100049, China}
\affiliation{Institute of Theoretical Physics, Chinese Academy of Sciences, Beijing 100190, China}

\begin{abstract}
A star's full metric fixes geodesics for given initial data yet need not reveal whether its particles favor any direction.
We construct an infinite-dimensional family of regular, static Einstein--Vlasov spheres of finite radius that generate the same perfect-fluid spacetime.
Only one has an isotropic velocity distribution.
In another, at one radius and speed, the probability per steradian is nearly five times as high radially as tangentially.
Pressure excesses at different speeds can cancel exactly.
In this family, the radial profile of a weighted fourth angular moment fixes orbit weights.
\end{abstract}
\maketitle

\paragraph*{Introduction---}
In Wheeler's words, ``matter tells spacetime how to curve'' and ``spacetime tells matter how to move''~\mbox{\cite{MTW1973,Wheeler1990}}.
But does spacetime ``know'' how matter actually moves?
In a collisionless star, the particles themselves generate the metric that determines their orbits for given initial conditions.
Knowing this metric from the center to infinity fixes the full stress-energy tensor through Einstein's equations.
Unequal pressures in the local rest frame reveal an anisotropic velocity distribution.
Equal pressures at a point are less conclusive, since contributions to the pressure difference can cancel across speeds~\cite{Andreasson2011}.
In a static, spherically symmetric equilibrium, however, the phase-space density is constant along each orbit, linking different radii.
A single distribution must reproduce the energy density and isotropic pressure prescribed by a perfect-fluid metric at \emph{every radius}.
Under these constraints, does the full metric reveal whether particles at \emph{each speed} are equally likely to move in all directions?

An isotropic velocity distribution guarantees isotropic pressure~\cite{Fackerell1968}.
In 1971, Treciokas and Ellis~\cite{TreciokasEllis1971} showed that the converse can fail for massless particles in a Robertson--Walker universe.
In 1986, Maharaj and Maartens~\cite{MaharajMaartens1986} asked whether it holds for static collisionless gases. They doubted it but found no static counterexample.
A year later, Dejonghe~\cite{Dejonghe1987} constructed Newtonian stellar systems with identical mass density and velocity-dispersion profiles but different orbital populations.
Preserving a relativistic metric requires matching both the stresses and the full energy density, including kinetic energy.
Recovering one distribution consistent with these moments~\cite{PogorelovKandrup1996} leaves open whether they fix its angular symmetry.
In 2018, Gauy and Ramos-Caro~\cite{GauyRamosCaro2018} argued that for static, spherically symmetric, asymptotically flat collisionless systems, isotropic pressure requires the distribution to depend on particle energy alone.
They later invoked this restriction in a post-Newtonian study of galactic rotation curves~\cite{GauyRamosCaro2020}.

For static, spherically symmetric stars, our answer is no.
Two self-consistent collisionless equilibria can generate exactly the same perfect-fluid spacetime even though only one has an isotropic velocity distribution.
Within the family we construct, measuring a single weighted fourth angular moment of the local momentum distribution at each radius suffices to recover the orbit weights that the geometry alone cannot fix.

\paragraph*{Two equilibria, one spacetime---}
Let $f$ be the phase-space density of a single species of unit rest mass ($G=c=1$).
In a static orthonormal frame, a particle with momentum $\mathbf q$ has energy $\epsilon=\sqrt{1+q^2}$, where $q=|\mathbf q|$.
Let $\mu$ be the cosine of the angle between $\mathbf q$ and the outward radial direction.
With $p_t$ the pressure along either tangential axis, we have
\begin{equation}
 p_r-p_t=\int \frac{q^2}{\epsilon}\,P_2(\mu) f\,d^3q ,
 \qquad P_2(\mu)=\tfrac12(3\mu^2-1).
 \label{eq:flux}
\end{equation}
At a given radius, a static observer can sort particles by speed.
For an isotropic velocity distribution, each speed group contributes equally to $p_r$ and $p_t$.
In the second equilibrium there are radii where excess radial pressure at some speeds exactly offsets excess tangential pressure at others.
Yet a single orbit can cross many shells.
A particle may move nearly radially in one shell and nearly tangentially in another.
A redistribution that restores pressure isotropy in one shell may therefore break it in another.
How can we redistribute particles among orbits while preserving the energy density $\rho$ and both pressures $p_r=p_t=p$ at \mbox{\emph{every} radius?}

In the static metric
\begin{equation}
 ds^2=-N^2dt^2+\frac{dR^2}{1-2m/R}+R^2d\omega^2 ,
 \label{eq:metric}
\end{equation}
with areal radius $R$, $N(\infty)=1$, and unit sphere metric $d\omega^2$, the conserved energy and angular momentum magnitude obey
\begin{equation}
 E=N\epsilon,\qquad L^2=R^2q^2(1-\mu^2).
 \label{eq:EL}
\end{equation}
Any differentiable $f(E,L^2)$ therefore solves the stationary Vlasov equation~\cite{Rein1994}.
At fixed $R$ and speed, $L$ ranges from zero for radial motion to $Rq$ for tangential motion, as at a radial turning point.
To obtain a regular star of finite radius, we impose an upper cutoff $E_0$ on the conserved energy $E$~\cite{ReinRendall1993,AndreassonRein2007}.
The isotropic reference distribution satisfies $f_*(E)=0$ for \mbox{$E\ge E_0$}.
Define
\begin{equation}
 s=E^2/E_0^2,\qquad \zeta=N^2/E_0^2,\qquad u=R^2 .
 \label{eq:variables}
\end{equation}
Since $s=\zeta(1+q^2)$, a particle can reach only shells with $\zeta\le s$.
We choose
\begin{equation}
 f_*=\sqrt{s}\,g_*(s),\qquad
 g_*(s)=C(1-s)_+^{5/4},\quad C>0 ,
 \label{eq:seed}
\end{equation}
where the subscript $+$ denotes the positive part.
The exponent $5/4$ gives a $C^1$ cutoff and satisfies the compact-support criterion of Rein and Rendall~\cite{ReinRendall2000}.
For $0<\zeta_c=\zeta(0)<1$ the star has finite mass $M$ and radius $R_\star$.
At the surface $N(R_\star)=E_0$ and the allowed momentum range shrinks to zero.
Matching to the Schwarzschild exterior gives $E_0^2=1-2M/R_\star$.

\begin{figure*}[t]
\includegraphics[width=\textwidth]{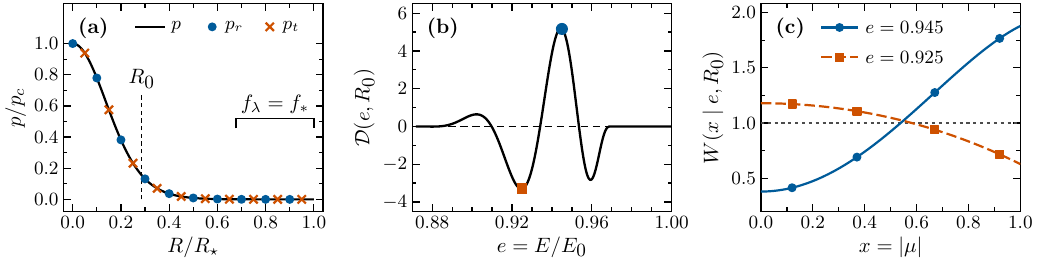}
\caption{\label{fig:star}Two collisionless equilibria with the same metric.
(a) The line shows $p/p_c$ for $f_*$, with $p_c=p(0)$. Circles and crosses show $p_r/p_c$ and $p_t/p_c$ for $f_\lambda$ at alternating radii. The bracket marks the outer layer where the distributions coincide.
(b) At $R_0\simeq0.286R_\star$, $\mathcal D(e,R_0)\,de$ is the contribution of an energy bin to $(p_r-p_t)/p$. The radial and tangential excesses contribute $+7.15\%$ and $-7.15\%$, respectively.
(c) Probability density of $x=|\mu|$ at the two energies marked in (b). Motion is tangential at $x=0$ and radial at $x=1$. The dotted line denotes isotropy.}
\end{figure*}

Replacing $f_*(E)$ by $f(E,L^2)$ lets us reweight orbits of equal energy.
How can contributions from different powers of $L^2$ cancel in both pressures?
For a term $\sqrt{s}\,L^{2j}h_j(s)$, angular integration gives~\cite{GauyRamosCaro2018}
\begin{equation*}
 \delta p_{t,j}=(j+1)\delta p_{r,j}.
\end{equation*}
The three terms proportional to $1$, $L^2$, and $L^4$ can change the radial pressure in the ratio $1:{-2}:1$.
Their contributions to the tangential pressure then occur in the ratio $1:{-4}:3$.
Both sums vanish.
We therefore consider
\begin{equation}
 f_\lambda=f_*+\lambda\sqrt{s}\,[h_0(s)+L^2h_1(s)+L^4h_2(s)] .
 \label{eq:df}
\end{equation}
Varying $\lambda$ reweights whole orbits.
Inward and outward passages retain equal weights, so there is no net radial flux.
We set $h_j(s)=0$ for $s\ge b$, with $\zeta_c<b<1$.
Since $s\ge \zeta$, no reweighted orbit reaches the outer layer $\zeta\ge b$ marked in Fig.~\ref{fig:star}(a).
We next ask whether a single choice of $h_j(s)$ can sustain this cancellation at every radius while preserving the energy density.

\paragraph*{What the metric fixes---}
Each shell samples a different range of energies and angular momenta in Eq.~\eqref{eq:df}.
In the static frame, $q^{\hat a}=(\epsilon,\mathbf q)$ and $T^{\hat a\hat b}=\int q^{\hat a}q^{\hat b}f_\lambda\,d^3q/\epsilon$~\cite{AcunaCardenas2022}.
Each $h_j$ changes the radial pressure by $\delta p_{r,j}=u^j\delta A_j(\zeta)$ per unit $\lambda$.
Using $L^2=uq^2(1-\mu^2)$ and $s=\zeta(1+q^2)$, we obtain
\begin{align}
 K_j&=\pi\!\int_{-1}^1\mu^2(1-\mu^2)^j\,d\mu
     =\pi\,\mathrm{B}(\tfrac32,j+1),\notag\\
 \delta A_j(\zeta)&=\frac{K_j}{\zeta^{j+2}}\int_\zeta^1(s-\zeta)^{j+3/2}h_j(s)\,ds .
 \label{eq:forward}
\end{align}
Here $\mathrm B$ is the beta function.
Only particles with $s\ge \zeta(R)$ can reach a shell of radius $R$.

Slow particles can carry substantial rest energy yet exert little pressure.
Matching both pressures in one shell therefore need not fix $\rho$.
What changes when the pressures agree at \mbox{\emph{every} radius?}
The two populations then share the same radial pressure gradient.
In the common metric, the Vlasov equation relates this gradient to $\rho$ through radial force balance~\cite{BowersLiang1974,AndreassonRein2007},
\begin{equation}
 \frac{dp_r}{dR}=-\frac{N'}{N}(\rho+p_r)+\frac{2}{R}(p_t-p_r).
 \label{eq:balance}
\end{equation}
Einstein's equations give $N'/N=\tfrac{m+4\pi R^3p}{R(R-2m)}>0$ throughout the stellar interior, excluding the center.
Hence matching both pressures at every radius also fixes $\rho$, including at the center by continuity.

Following the Newtonian augmented-density approach~\cite{Dejonghe1986,An2011}, we treat $\zeta$ and $u$ as independent and define the auxiliary pressure
\begin{equation*}
 \mathcal P_\lambda(\zeta,u)=\mathcal P_*(\zeta)
 +\lambda\sum_{j=0}^2 u^j\delta A_j(\zeta).
\end{equation*}
Equation~\eqref{eq:forward} with $j=0$ and $h_0$ replaced by $g_*$ gives the reference pressure $\mathcal P_*$.
For either population, $p_r(R)=\mathcal P(\zeta(R),R^2)$.
Using $\delta p_{t,j}=(j+1)\delta p_{r,j}$ and the chain rule in Eq.~\eqref{eq:balance} gives
\begin{equation}
 \mathcal P=p_r,\quad
 \partial_u\mathcal P=\frac{p_t-p_r}{u},\quad
 \partial_\zeta\mathcal P=-\frac{\rho+p_r}{2\zeta}.
 \label{eq:moments}
\end{equation}
Through Einstein's equations the metric fixes $\mathcal P$ and both first derivatives along the stellar profile.
At each $\zeta$ the star samples just one $u=U(\zeta)$, where isotropic pressure sets $\partial_u\mathcal P=0$.
Can two orbital populations match these data at every radius yet differ in the second derivative $\partial_u^2\mathcal P$?
For the family in Eq.~\eqref{eq:df}, $\mathcal P$ is at most quadratic in $u$ at fixed $\zeta$.
Matching its value and slope at $u=U(\zeta)$ forces any nonzero difference to have a double zero there.
Adapting an idea from Dejonghe's Newtonian construction~\cite{Dejonghe1987}, we write the most general such difference as
\begin{equation}
 \mathcal P_\lambda-\mathcal P_*=\lambda H(\zeta)[u-U(\zeta)]^2 .
 \label{eq:square}
\end{equation}
Both first derivatives of the difference vanish along the stellar profile, while $\partial_u^2\mathcal P$ changes by $2\lambda H(\zeta)$.
The stress data thus leave an entire function undetermined.

\paragraph*{Realizing the change with particles---}
Can a single nonnegative distribution that is constant along each orbit realize this freedom?
Choose a nonzero smooth $H$ supported on $[a,b]\subset(\zeta_c,1)$.
Expanding Eq.~\eqref{eq:square} in powers of $u$ gives the changes in the pressure coefficients per unit $\lambda$,
\begin{equation}
 (\delta A_0,\delta A_1,\delta A_2)=H(U^2,-2U,1).
 \label{eq:targets}
\end{equation}
Along the stellar profile $u=U(\zeta)$, these changes cancel in both pressures.

Moving inward from $\zeta=b$, we can reweight successively lower-energy orbits to restore the local pressure balance.
These orbits cannot reach the outer shells already in balance.
For each $j$, differentiating \mbox{$F_j(\zeta)=\zeta^{j+2}\delta A_j(\zeta)$} a total of $j+2$ times reduces Eq.~\eqref{eq:forward} to an Abel equation for $h_j$.
As in isotropic models~\cite{Eddington1916,Fackerell1968,DeRijcke2014}, Abel inversion gives the unique solution
\begin{equation}
 h_j(s)=\frac{2(-1)^{j+3}}{\pi^2 j!}
 \int_s^1\frac{F_j^{(j+3)}(\bar\zeta)}{\sqrt{\bar\zeta-s}}\,d\bar\zeta .
 \label{eq:inverse}
\end{equation}
All upper boundary terms vanish because $F_j$ vanishes near $\zeta=1$.
Thus each choice of $H$ fixes the orbit weights, while the stress data leave $H$ free.
For smooth $H$, Eq.~\eqref{eq:inverse} gives bounded, continuously differentiable $h_j$.
The corrections vanish for $s\ge b$ but may extend below $a$.
At the center, $L^2$ vanishes for every particle, so the velocity distribution remains isotropic.

Some orbits must lose particles.
Near the cutoff, even a small decrease could make $f_\lambda$ negative.
All affected orbits, however, satisfy $s<b<1$, so~\mbox{$g_*(s)\ge C(1-b)^{5/4}>0$}.
At fixed $R$ and $E$, Eqs.~\eqref{eq:EL} and \eqref{eq:variables} give $L^2=L_{\max}^2(1-\mu^2)$, where $L_{\max}^2(R,E)=R^2q^2=U(\zeta)(s/\zeta-1)$ is attained for tangential motion.
The maximum fractional change in the distribution per unit amplitude is
\begin{equation}
 \mathcal B=\max_{\substack{\zeta_c\le \zeta\le s\le b\\0\le L^2\le L_{\max}^2}}
 \frac{|h_0(s)+L^2h_1(s)+L^4h_2(s)|}{g_*(s)} .
 \label{eq:bound}
\end{equation}
Since both the corrections and the accessible angular momenta are bounded, $0<\mathcal B<\infty$ for $H\ne0$.
Every amplitude satisfying $|\lambda|\mathcal B<1$ therefore gives
$f_\lambda\ge(1-|\lambda|\mathcal B) f_*\ge0$ throughout the physical mass shell.

Both distributions are even in each momentum component, so the energy flux and off-diagonal stresses vanish.
The double zero in Eq.~\eqref{eq:square} preserves both pressures.
By Eq.~\eqref{eq:balance}, the energy densities then agree at every radius.
Thus, for every $\lambda$ satisfying $|\lambda|\mathcal B<1$,
\begin{equation}
 G_{\alpha\beta}[g]=8\pi T_{\alpha\beta}[g,f_*]
                     =8\pi T_{\alpha\beta}[g,f_\lambda] .
 \label{eq:einstein}
\end{equation}
Each population generates the very metric whose geodesics its particles follow.
Yet the particles need not be equally likely to move in all directions.
Since $\delta A_2=H$, a nonzero $H$ requires $h_2\ne0$ over an interval of accessible energies.
At any such energy, consider a noncentral shell where the particles have nonzero speed.
For $\lambda\ne0$, the $L^4$ term in Eq.~\eqref{eq:df} produces a $\mu^4$ dependence that the other terms cannot cancel.
Distinct choices of $\lambda H$ thus yield an infinite-dimensional family of equilibria with the same metric.

\paragraph*{A finite star---}
How pronounced can the directional preference be in a concrete stellar model?
We first determine the geometry shared by both equilibria.
For the isotropic distribution in Eq.~\eqref{eq:seed}, Eqs.~\eqref{eq:forward} and \eqref{eq:moments} give
\begin{equation}
 p=p_{\mathrm{sc}}\,\frac{(1-\zeta)^{15/4}}{\zeta^2},\qquad
 \rho=p\left(3+\frac{15\zeta}{2(1-\zeta)}\right)
 \label{eq:profile}
\end{equation}
inside the star, with $p_{\mathrm{sc}}=C K_0\mathrm{B}(5/2,9/4)$. Both vanish for $\zeta\ge1$.
The stellar structure equations~\mbox{\cite{Tolman1939,OppenheimerVolkoff1939}} take the form
\begin{equation}
 \frac{dm}{dR}=4\pi R^2\rho,\qquad
 \frac{d\zeta}{dR}=\frac{2\zeta(m+4\pi R^3p)}{R(R-2m)} .
 \label{eq:tov}
\end{equation}
Measuring lengths in units of $p_{\mathrm{sc}}^{-1/2}$, we integrate from a regular center with $m(0)=0$ and $\zeta(0)=0.64$ to the surface $\zeta=1$.
The star has compactness $M/R_\star\simeq0.0563$ and central redshift $1/N(0)-1\simeq0.327$.
With $a=0.68$, $b=0.94$, and $p_c=p(0)$, we choose
\begin{equation}
 H(\zeta)=\frac{p_c}{R_\star^4}
 \left[\frac{4(\zeta-a)(b-\zeta)}{(b-a)^2}\right]_+^8 ,
 \qquad \lambda=\frac{0.8}{\mathcal B} .
 \label{eq:bump}
\end{equation}
The eighth power ensures the differentiability required by Eq.~\eqref{eq:inverse}.
Equation~\eqref{eq:bound} then gives \mbox{$0.2f_*\le f_\lambda\le1.8f_*$}.

Figure~\ref{fig:star}(a) shows that both principal pressures match the reference pressure throughout the star.
The full velocity distributions also agree from $R_b\simeq0.678R_\star$, where $\zeta(R_b)=b$, to the surface.
Even the entire metric and complete velocity data across this outer $32\%$ of the stellar radius cannot reveal whether particles deeper inside favor any direction.
By localizing $H$ near $\zeta_c$, we can even confine this ambiguity to a core containing an arbitrarily small fraction of the particles.
At $R_0\simeq0.286R_\star$, where $\zeta(R_0)=0.76$, consider particles of local speed $v\simeq0.386$.
All directions are equally probable in $f_*$.
As we show below, the probability density per unit solid angle in $f_\lambda$ is $4.95$ times as high radially as tangentially.
How can such a pronounced directional preference leave the pressure isotropic?

\paragraph*{Sorting particles by speed---}
To see how the pressures balance, a static observer groups the particles by speed.
At fixed $R$, each speed $v=q/\epsilon=\sqrt{1-\zeta/e^2}$ corresponds to a unique $e=E/E_0=\sqrt{s}$.
Let $\mathcal D(e,R)\,de$ denote the contribution of particles in $[e,e+de]$ to $(p_r-p_t)/p(R)$.
Positive and negative values indicate excess radial and tangential pressure, respectively.
For the isotropic population $f_*$, $\mathcal D$ vanishes at every speed.
No anisotropic member of the family in Eq.~\eqref{eq:df} can satisfy this condition at every radius.
To see this, we substitute $f_\lambda$ into Eq.~\eqref{eq:flux} and integrate over directions at fixed energy, obtaining
\begin{equation}
 \mathcal D=-\frac{2e\lambda(s-\zeta)^{3/2}L_{\max}^2}{\zeta^2p(R)}
     [K_1 h_1+2L_{\max}^2 K_2 h_2],
 \label{eq:spectrum}
\end{equation}
for $\sqrt{\zeta}<e<1$, with $h_j$ evaluated at $s=e^2$.
Fix an energy $\zeta_c<s<b$ for which $h_2(s)\ne0$.
As the radius varies, $L_{\max}^2=R^2(s/\zeta-1)$ takes a continuous range of positive values, whereas the bracket in Eq.~\eqref{eq:spectrum} can vanish for at most one of them.
Hence, for $\lambda\ne0$, some shells have a nonvanishing spectrum.
On each such shell, $\mathcal D$ must take both signs because its integral vanishes.

At $R_0$, the pressure excess is radial at $e=0.945$ and tangential at $e=0.925$ [Fig.~\ref{fig:star}(b)].
To compare directions at fixed energy, we use the probability density of $x=|\mu|$,
\begin{equation}
 W(x\mid e,R)=\frac{f_\lambda(E,L_{\max}^2(1-x^2))}
 {\int_0^1 f_\lambda(E,L_{\max}^2(1-y^2))\,dy} ,
 \label{eq:pdf}
\end{equation}
where the second argument is $L^2$.
The probability density per unit solid angle is $dP/d\Omega=W/(4\pi)$, with $W=1$ for isotropic motion.
At $e=0.925$, corresponding to the lower speed $v\simeq0.334$, the preference reverses.
The probability per steradian is now $1.88$ times as high tangentially as radially [Fig.~\ref{fig:star}(c)].
By Eq.~\eqref{eq:flux}, each speed group's contribution to the pressure difference depends on its local number density $dn$, the momentum flux per particle $q^2/\epsilon$, and its angular distribution $W$.
Summing over speeds gives
\begin{equation}
 \int \mathcal D(e,R_0)\,de=0,\qquad
 \int |\mathcal D(e,R_0)|\,de\simeq0.1431 .
 \label{eq:areas}
\end{equation}
The signed integral vanishes exactly at every interior radius.
At $R_0$, groups with radial and tangential pressure excesses contribute $+7.15\%$ and $-7.15\%$ of the local pressure, respectively, to $p_r-p_t$.
Pressure isotropy requires only $\int\mathcal D\,de=0$, allowing contributions at different energies to cancel.
This distinction is relevant to Proposition~1 of Ref.~\cite{GauyRamosCaro2018}.
For relativistic counterparts~\cite{Buchdahl1964,NguyenLingam2013} of Newtonian hypervirial models~\cite{EvansAn2005}, we show in the End Matter that $p_t=kp_r$ need not imply $f=\xi(E)L^{2(k-1)}$ for $k=1,2$.

Even within a single speed group, equal pressures need not imply equally probable directions.
At fixed $e$ and $R$, Eq.~\eqref{eq:df} makes $W$ an even polynomial of degree at most four, so
\begin{equation*}
 W(x\mid e,R)=1+c_2(e,R)P_2(x)+c_4(e,R)P_4(x),
\end{equation*}
where $P_4(x)$ is the fourth Legendre polynomial.
Since $\int_0^1 P_2W\,dx=c_2/5$, the group's contribution to $p_r-p_t$ is $(q^2/\epsilon)(c_2/5)\,dn$.
At $R_0$, $\mathcal D$ vanishes at $e\simeq0.9341$, between the two energies marked in Fig.~\ref{fig:star}(b).
There $c_2=0$ but $c_4\simeq-0.167$.
The probability per steradian is highest in oblique directions, at $x=\sqrt{3/7}$, about $29\%$ above its radial value.

\paragraph*{What would distinguish the populations?---}
The directional preference that survives at this zero resides entirely in the $P_4$ component.
Generated by the $L^4$ term in Eq.~\eqref{eq:df}, this component contributes nothing to the pressure difference at any speed because $P_4$ is orthogonal to $P_2$.
To recover the orbit weights without resolving individual speeds, we keep the momentum weight in Eq.~\eqref{eq:flux} and replace $P_2$ by $P_4$.
Since $\int_0^1 P_4 W\,dx=c_4/9$, the resulting moment is
\begin{equation*}
 \Pi_4(R)=\int\frac{q^2}{\epsilon}P_4(\mu)f_\lambda\,d^3q
 =\frac19\int\frac{q^2}{\epsilon}c_4(e,R)\,dn .
\end{equation*}
By orthogonality, only the $L^4$ term contributes to $\Pi_4$.
Angular integration gives $\Pi_4=\lambda\delta p_{r,2}/3$, one-third of that term's contribution to $p_r$.
Equation~\eqref{eq:targets} then gives
\begin{equation}
 \Pi_4(R)=\frac{\lambda R^4}{3}H(\zeta)
 =\frac{R^4}{6}\left.\partial_u^2\mathcal P_\lambda\right|_{u=U(\zeta)} .
 \label{eq:piFour}
\end{equation}
A local measurement of $\Pi_4$ thus supplies precisely the second derivative of the auxiliary pressure that the metric leaves undetermined in Eq.~\eqref{eq:square}.

Yet in the core of our finite star, $\Pi_4$ vanishes in both equilibria and can no longer distinguish their velocity distributions.
In Newtonian stellar dynamics, fourth velocity moments can constrain anisotropy even when velocity dispersions alone are inconclusive~\cite{RichardsonFairbairn2013}.
To test whether faster and slower particles favor different directions in the core, we give faster particles greater weight.
An extra factor of $q^2$ in the integrand yields a fourth moment of the momentum distribution,
\begin{equation}
 D_4(R)=\int\frac{q^4}{\epsilon}P_4(\mu)f_\lambda\,d^3q
 =\frac19\int\frac{q^4}{\epsilon}c_4(e,R)\,dn .
 \label{eq:fourDef}
\end{equation}
Using $q^2=(s-\zeta)/\zeta$ and $(s-\zeta)^{9/2}=\tfrac92\int_\zeta^s(s-\bar\zeta)^{7/2}\,d\bar\zeta$, we interchange the integrations in Eq.~\eqref{eq:forward} for $j=2$ to obtain
\begin{equation}
 D_4(R)=\frac{3\lambda R^4}{2\zeta^5}\int_\zeta^1 \bar\zeta^4 H(\bar\zeta)\,d\bar\zeta .
 \label{eq:fourth}
\end{equation}
Even at one radius, $D_4$ depends on $H$ over a whole interval.
For $\lambda>0$ and nonnegative $H$ with upper support endpoint $b$, $D_4$ is positive at \emph{every} $0<R<R_b$.
It vanishes for $f_*$.
In our finite star, $H=0$ throughout the core $0<R<R_a$, where $\zeta(R_a)=a$ and $R_a\simeq0.1513R_\star$.
At $R=0.10R_\star$, for example, $\Pi_4=0$ yet $D_4/p\simeq2.15\times10^{-6}$.
The vanishing of $\Pi_4$ thus conceals an exact cancellation of contributions from different speeds.
A single measurement of $D_4$ anywhere in $0<R<R_b$ distinguishes this~pair.

With $R=R(\zeta)$ for $\zeta_c<\zeta<1$, Eqs.~\eqref{eq:piFour} and \eqref{eq:fourth} give
\begin{equation}
 \lambda H(\zeta)=\frac{3\Pi_4(R)}{R^4}
 =-\frac{2}{3\zeta^4}\frac{d}{d\zeta}
 \left[\frac{\zeta^5D_4(R)}{R^4}\right].
 \label{eq:recover}
\end{equation}
Thus $\Pi_4$ gives $\lambda H$ pointwise, and $D_4$ gives it after one radial derivative.
Given the metric and $f_*$, Eqs.~\eqref{eq:targets} and \eqref{eq:inverse} then recover all three functions $\lambda h_j(s)$.
At a single radius, one moment can reveal a difference that the other misses.
Their full radial profiles carry the same information about the orbit weights.
Within the family in Eq.~\eqref{eq:df}, either exact profile uniquely determines $f_\lambda$.

\paragraph*{Conclusion---}
In our family of static, spherically symmetric Einstein--Vlasov stars, even the set of occupied orbits is identical.
Infinitely many ways of weighting these orbits generate exactly the same perfect-fluid spacetime.
Only one member of this family has an isotropic velocity distribution at every radius and speed.
This answers the question posed by Maharaj and Maartens~\cite{MaharajMaartens1986}.
Assuming $f=f(E)$ assigns the same phase-space density to all orbits of a given energy, an assumption that the geometry alone cannot justify.

In Wheeler's language~\mbox{\cite{MTW1973,Wheeler1990}}, spacetime tells each particle how to move.
Yet the geometry generated by the particles themselves need not determine how they populate the orbits.

\bibliography{references}
\clearpage
\begingroup
\linespread{0.95}\selectfont
\setlength{\abovedisplayskip}{4pt plus 1pt minus 1pt}
\setlength{\belowdisplayskip}{\abovedisplayskip}
\setlength{\abovedisplayshortskip}{2pt plus 1pt minus 1pt}
\setlength{\belowdisplayshortskip}{\abovedisplayskip}
\setlength{\jot}{2pt}
\setlength{\intextsep}{6pt plus 1pt minus 1pt}
\section*{End Matter}

\paragraph*{Numerical checks of the finite star---}
We integrate Eq.~\eqref{eq:tov} by fourth-order Runge--Kutta from
$m=4\pi\rho_cR^3/3+O(R^5)$ and
$\zeta=\zeta_c+4\pi \zeta_c(\rho_c/3+p_c)R^2+O(R^4)$.
For $\zeta_c=0.64$ and $p_{\mathrm{sc}}=1$, we obtain $R_\star\simeq0.8246645$, $M\simeq0.0464053$, $E_0\simeq0.94205$, and $\lambda\simeq0.040698$.
Taylor expansion of Eq.~\eqref{eq:tov} in $\zeta$ supplies the derivatives in Eq.~\eqref{eq:inverse}.
Halving the maximum radial step to $10^{-4}$ and doubling the number of Taylor intervals to 256 preserves these digits.
For Eq.~\eqref{eq:bound}, we test the quadratic in $L^2$ at both endpoints of $[0,\max_R L_{\max}^2(R,E)]$ and at any interior vertex, then refine the maxima over $s$.
The positivity bound uses the exact maximum.

For even integrands we use $d^3q=2\pi q\,ds\,dx/\zeta$ and Gauss--Legendre quadrature with six angular nodes and $n_q$ nodes per Abel integral and energy interval (split at $a,b$).
Table~\ref{tab:convergence} shows the convergence at $R_0$. For the absolute integral we also split at the zeros of $\mathcal D$.

\begin{table}[htb]
\caption{\label{tab:convergence}Quadrature convergence at $R_0\simeq0.286R_\star$.
For $n_q$ nodes per interval, the integrals measure the net and absolute contributions to $(p_r-p_t)/p$.
$\Delta$ is the maximum relative error in $\rho,p_r,p_t$ against Eq.~\eqref{eq:profile}.}
\begin{ruledtabular}
\begin{tabular}{cccc}
$n_q$ & $\int\mathcal D\,de$ & $\int|\mathcal D|\,de$ & $\Delta$ \\
\hline
16 & $3.92\times10^{-6}$  & 0.143052 & $6.40\times10^{-6}$ \\
32 & $3.50\times10^{-9}$  & 0.143052 & $5.33\times10^{-9}$ \\
64 & $6.08\times10^{-12}$ & 0.143052 & $9.16\times10^{-12}$ \\
96 & $1.57\times10^{-13}$ & 0.143052 & $2.36\times10^{-13}$ \\
\end{tabular}
\end{ruledtabular}
\end{table}

For $n_q=96$ and $R/R_\star=0,0.05,\ldots,0.95$, $\Delta<3\times10^{-13}$.
Direct integration gives absolute errors below $3\times10^{-14}$ in $\Pi_4/p$ and $9\times10^{-15}$ in $D_4/p$.
At $R_0$, a five-point derivative in Eq.~\eqref{eq:recover} with $\Delta\zeta=0.0003125$ recovers $\lambda H$ to relative error below $10^{-8}$.

At $R_0$ we locate sign changes of $\mathcal D$ and $h_2$ by bisection to separate the contributions in Eqs.~\eqref{eq:areas} and \eqref{eq:fourDef}, respectively, since $c_4$ has the sign of $\lambda h_2$.
We integrate the totals without these extra splits.
Although $c_4<0$ at the zero of $\mathcal D$ near $e=0.9341$, $D_4$ is positive.
Groups with $c_4>0$ and $c_4<0$ contribute $+2.60549$ and $-2.26576$, respectively, in units of $10^{-3}p(R_0)$.
The net $D_4/p\simeq3.39727\times10^{-4}$ is $6.97\%$ of the sum of their magnitudes.

\paragraph*{Constant pressure ratios---}
The proof of Proposition~1 in Ref.~\cite{GauyRamosCaro2018} (preprint, \href{https://arxiv.org/pdf/1707.08666v1\#page=5}{p.~5}, after Eqs.~(24) and (25)) imposes $p_t=k p_r$ on the $L$ integrals at fixed $E$.
Both $f_*$ and $f_\lambda$ are bounded at $L=0$, so $\lim_{L\to0}L^2f=0$ and the boundary term in the integration by parts vanishes.

We take $n=2$ (relativistic Plummer) or $4$ in Sec.~V of that preprint, Eqs.~(37)--(39).
Set $k=J+1=n/2$ and $E_0=1$.
With unit length scale and isotropic radius $r$,
\begin{align}
 w&=\frac{\eta}{(1+r^n)^{1/n}},\quad
 \eta=\frac1{20},\quad N=\frac{1-w}{1+w},\notag\\
 ds^2&=-N^2dt^2+(1+w)^4(dr^2+r^2d\omega^2).
 \label{eq:models}
\end{align}
Both spheres have infinite extent, regular centers with $N(0)=19/21$, and ADM mass $2\eta$.
From $N=\sqrt{\zeta}$ and $R=r(1+w)^2$ we obtain
\begin{equation}
 U(\zeta)=\frac{16}{(1+N)^4}
 \left[\left(\eta\frac{1+N}{1-N}\right)^n-1\right]^{2/n}.
 \label{eq:U}
\end{equation}
With $w'=dw/dr$, Einstein's equations give
\begin{align}
 8\pi p_r&=-\frac{4(w'^2+ww'/r)}{(1-w)(1+w)^5},\notag\\
 p_r&=u^J A_J(\zeta),\qquad A_J=C_n(1-N)^{2n+2}/N,\notag\\
 p_t&=\tfrac n2p_r,\qquad
 \rho=\frac{2(n+1)N}{1-N}p_r ,
 \label{eq:extended}
\end{align}
where $C_n=(2^{2n+3}\pi\eta^{2n})^{-1}$.

\paragraph*{Positive reference populations---}
For the reference population $f_*=\sqrt{s}\,L^{2J}g_*(s)$, Eq.~\eqref{eq:forward} maps $g_*$ to $A_J$ at $j=J$.
We obtain $g_*$ from Eq.~\eqref{eq:inverse} with $F_J=\zeta^{J+2}A_J$.
The zero at $\zeta=1$ eliminates the boundary terms.
Here $dN/dR>0$ for $r>0$, so Eqs.~\eqref{eq:forward} and \eqref{eq:moments} with $\mathcal P=u^J A_J(\zeta)$ reproduce Eq.~\eqref{eq:extended}.
To check the sign, put $y=1-N$. Since $J=n/2-1$,
\begin{equation}
 (-\partial_\zeta)^{J+3}F_J=C_n N^{-3}y^{3n/2}Q_n(y),
\end{equation}
where direct differentiation gives
\begin{align}
 Q_2&=15-\tfrac{135}{2}y+\tfrac{369}{4}y^2-\tfrac{315}{8}y^3,\notag\\
 Q_4&=315-1890y+\tfrac{32265}{8}y^2
 -\tfrac{29325}{8}y^3+\tfrac{19305}{16}y^4 .
 \label{eq:pos}
\end{align}
On $0\le y\le2/21$, dropping positive powers with positive coefficients and bounding the negative terms gives
$Q_2\ge1255/147$ and $Q_4\ge406970/3087$.
The kernel $(\bar\zeta-s)^{-1/2}$ is positive, so $g_*(s)>0$ on $\zeta_c\le s<1$.
At cutoff $g_*$ vanishes as $(1-s)^{(3n+1)/2}$ and extends by zero with a continuous first derivative.

\paragraph*{Same pressure ratio, different orbit weights---}
Choose smooth $H$ supported strictly inside $(\zeta_c,1)$ and set
\begin{equation}
 \delta\mathcal P=u^J H(\zeta)[u-U(\zeta)]^2 .
\end{equation}
Use Eq.~\eqref{eq:inverse} with $(\delta A_J,\delta A_{J+1},\delta A_{J+2})=H(U^2,\allowbreak -2U,1)$.
The new population is
\begin{multline}
 f_\lambda=\sqrt{s}\,L^{2J}
 \big[g_*(s)+\lambda\big(h_J(s)+L^2h_{J+1}(s)\\
 {}+L^4h_{J+2}(s)\big)\big].
\end{multline}
Apply the bound \eqref{eq:bound} to the bracket with the indices shifted by $J$.
The common factor $L^{2J}$ allows a zero on radial orbits for $J=1$.
The largest altered energy is below unity, so the affected radii and angular momenta remain bounded.
For nonzero allowed $\lambda$ the bracket depends on $L$ on accessible orbits even though $p_t=(J+1)p_r$ everywhere.
At $n=4$ both pressures vanish at the center and the ratio is taken only for $r>0$.

For an independent check take $a=5/6$, $b=11/12$ and the bracket in Eq.~\eqref{eq:bump} raised to power 12 with unit prefactor.
At $r=0.25,1,1.7$ for each metric, direct integration of the signed distribution change gives residuals below $4\times10^{-31}$ in all three moments, each divided by the integral of the absolute value of its own integrand.
This check uses 46-digit arithmetic and 48 nodes in each energy and Abel integral.
\par
\endgroup
\end{document}